\documentclass[11pt,a4paper]{article}

\usepackage[T1]{fontenc}
\usepackage[utf8]{inputenc} % Remove if using LuaLaTeX or XeLaTeX
\usepackage{graphicx}
\usepackage{float}
\usepackage{amsmath,amssymb}
\usepackage{cite}
\usepackage[colorlinks=true,linkcolor=blue,citecolor=blue,urlcolor=blue]{hyperref}
\usepackage{orcidlink}
\usepackage{QCDEX2026}

\renewcommand{\vec}[1]{\boldsymbol{#1}}
\newcommand{\beq}{\begin{equation}}
\newcommand{\eeq}{\end{equation}}
\newcommand{\bea}{\begin{eqnarray}}
\newcommand{\eea}{\end{eqnarray}}
\def\eq#1{{Eq.~(\ref{#1})}}
\def\fig#1{\hyperref[#1]{Fig.~\ref*{#1}}}
\newcommand{\intl}{\int\limits}

\newcommand{\bas}{\bar{\alpha}_S}
\newcommand{\as}{\alpha_S}

\newcommand{\nn}{\nonumber}

\newcommand{\h}{\frac{1}{2}}

\newcommand{\Ga}{\Gamma}

\newcommand{\Lb}{\left(}
\newcommand{\Rb}{\right)}
\def\pom{{I\!\!P}}

\newcommand{\bg}{\bar\gamma}

\renewcommand{\vec}[1]{\boldsymbol{#1}}

\newcommand{\ga}{\gamma}

\makeatletter
\renewenvironment{thebibliography}[1]
  {\section*{References}%
   \list{\@biblabel{\@arabic\c@enumiv}}%
        {\settowidth\labelwidth{\@biblabel{#1}}%
         \leftmargin\labelwidth \advance\leftmargin\labelsep
         \leftskip\z@skip \rightskip\z@skip \parshape\z@
         \usecounter{enumiv}\let\p@enumiv\@empty
         \renewcommand\theenumiv{\@arabic\c@enumiv}}%
   \sloppy\clubpenalty4000 \widowpenalty4000 \sfcode`\.\@m}
  {\def\@noitemerr{\@latex@error{Empty `thebibliography' environment}\@ehc}\endlist}
\def\bibitem{\@ifnextchar[\@lbibitem\@bibitem}
\makeatother

\begin{document}

% Small workshop logo in the upper-left corner of the first page.
\noindent\includegraphics[width=0.4\textwidth]{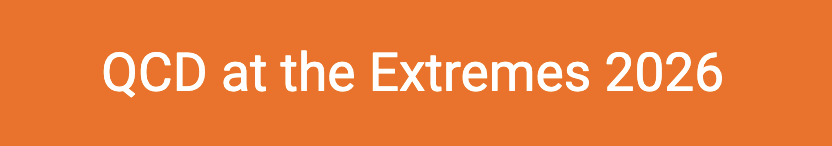}\par
\vspace{0.6em}
\begin{center}
  {\LARGE\bfseries Dipole-dipole scattering at high energies: An overview\par}
  \vspace{0.8em}
  {\large
    Carlos Contreras$^{1}$\orcidlink{0000-0003-1213-2644} \quad and \quad Jos\'e Garrido$^{1,2*}$\orcidlink{0009-0004-8723-6696}\par}
  \vspace{0.5em}
  {\small
    $^{1}$Departamento de F\'isica, Universidad T\'ecnica Federico Santa Mar\'ia,  Avenida Espa\~na 1680, Casilla 110-V, Valpara\'iso, Chile\par
    $^{2}$Instituto de F\'isica, Pontificia Universidad Cat\'olica de Valpara\'iso, Avenida Universidad 330, Curauma, Valpara\'iso, Chile\par}
  \vspace{0.35em}
  {\small $^{*}$Corresponding author: \href{mailto:jose.garridom@sansano.usm.cl}{jose.garridom@sansano.usm.cl}\par}
  \vspace{0.35em}
  {\small\itshape refereed by the conveners of QCDEX2026\par}
\end{center}
\vspace{0.5em}

\begin{abstract}
In this contribution, we give an overview of elastic dipole-dipole scattering in QCD at high energies. The main goals of this contribution are threefold: (i)~to discuss an intuitive picture of dipole-dipole scattering at high energy, when parton saturation effects become important in both the projectile and target dipole wave functions; (ii)~to report on the theoretical progress that has been made in recent years in high-energy QCD toward calculating the dipole-dipole scattering amplitude including Pomeron loop effects; and (iii)~to discuss the implications of this amplitude for other high-energy processes, such as single and double diffraction. 

\end{abstract}

\noindent\textbf{Keywords:} High-energy QCD; parton saturation; BFKL Pomeron calculus; Pomeron loops; dipole-dipole scattering; diffractive production

\section{Introduction}

One of the central problems in quantum chromodynamics (QCD) is to determine the high-energy asymptotic behavior of scattering amplitudes for three classes of collisions: scattering of two dilute partonic systems (for example, dipole-dipole collisions), scattering of a dilute and a dense partonic system (for example, dipole-nucleus collisions), and scattering of two dense partonic systems (for example, nucleus-nucleus collisions).
Two widely used formulations of high-energy QCD are the Color Glass Condensate (CGC)/saturation approach
\cite{B,K,JIMWLK} and the Balitsky--Fadin--Kuraev--Lipatov (BFKL) Pomeron
calculus \cite{BFKL}. The two formalisms differ in how they encode
unitarization effects. In the saturation approach, unitarization is driven by parton saturation, whereas in the Pomeron calculus it is encoded through multiple Pomeron exchanges. These approaches have led to successful phenomenological descriptions of dilute-dense scattering. The description of dilute-dilute and dense-dense collisions is, however, still limited because it requires the resummation of the so-called
\textit{Pomeron loops}. These are BFKL Pomeron ladders that split into two and then merge into one again.

\begin{figure}[ht]
  \centering
  \leavevmode
  \setlength{\tabcolsep}{3em}
  \begin{tabular}{c c}
    \includegraphics[height=0.42\textwidth]{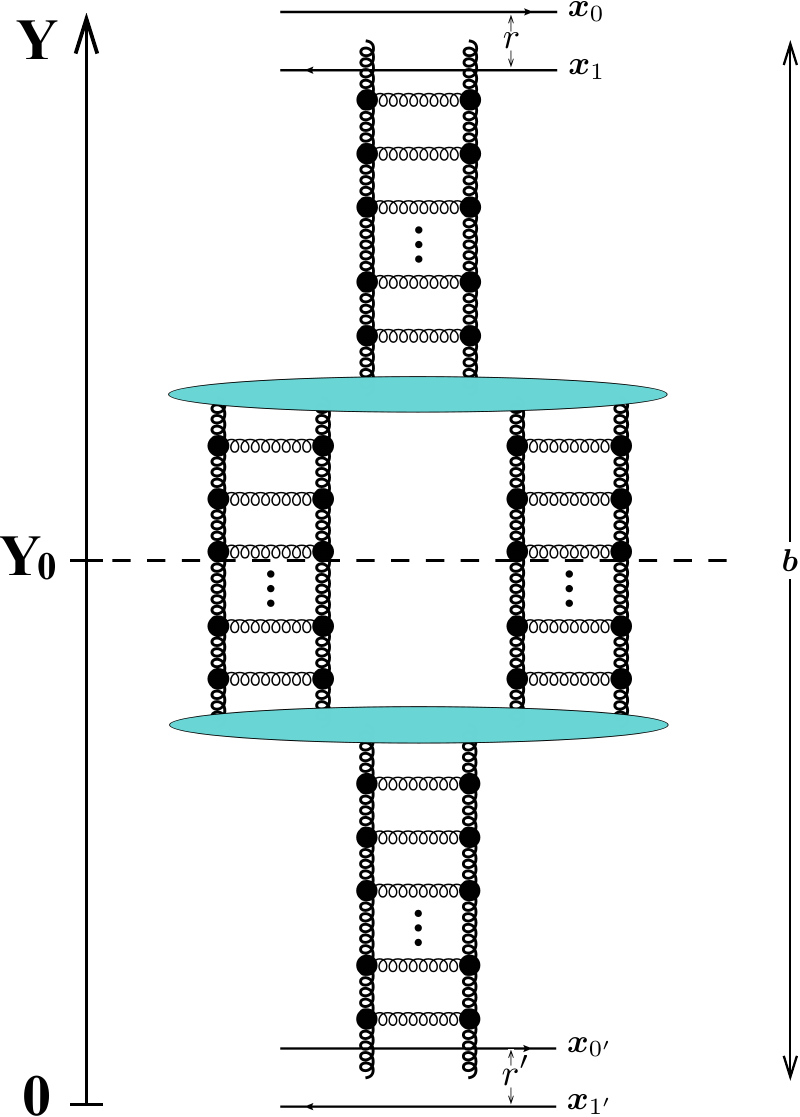} &
    \includegraphics[height=0.42\textwidth]{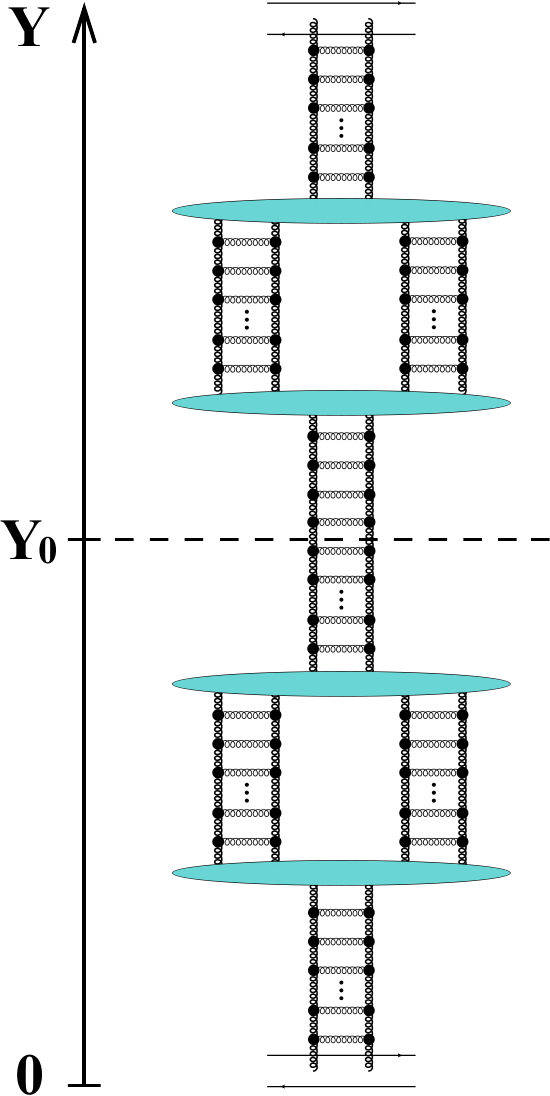} \\[0.8em]
    \hypertarget{pomA}{\textbf{A}} & \hypertarget{pomB}{\textbf{B}}
  \end{tabular}
  \caption{The two main Pomeron loop diagrams in the approach to dipole-dipole scattering: (A)~the large Pomeron loops and (B)~the short Pomeron loops. The ladder diagrams represent BFKL Pomerons~\cite{BFKL}, the green ovals represent triple-Pomeron vertices, and the solid lines represent quarks and antiquarks. The two-dimensional vectors $\vec x_{0}$, $\vec x_{1}$ ($\vec x_{0'}$, $\vec x_{1'}$) are the transverse coordinates of the heavy quark and antiquark in the projectile (target) dipole.}
  \label{pomdiag}
\end{figure}

Pomeron loops are mainly classified into two types: the large Pomeron loops
shown in Fig.~\hyperlink{pomA}{\ref*{pomdiag}A}, which cross $Y_0$ (the rapidity at which the two BFKL
Pomeron cascades interact), and the short Pomeron loops shown in
Fig.~\hyperlink{pomB}{\ref*{pomdiag}B}, which do not cross $Y_0$\footnote{Here the rapidity $Y_0$ is an artificial rapidity which does not enter the final answer.}. Refs.~\cite{IAMU,MUDI,KO05} conclude that retaining large Pomeron loops provides a good approximation to the high-energy dipole-dipole scattering cross section for rapidities $Y\lesssim 1/\as^4$, where $\as$ is the strong coupling constant.  

Although a general nonlinear evolution equation resumming large Pomeron loops is
still lacking, the two approaches are physically equivalent, since everything
calculated in the CGC/saturation approach can be expressed in the language of Pomeron calculus in the leading logarithmic approximation (LLA). Our treatment is based on this equivalence together with the $t$-channel unitarity of the BFKL Pomeron.

The paper is organized as follows. In Sec.~\ref{sec:loops} we define the dipole-dipole scattering amplitude in the dipole approach to QCD
and show that it can be written as a sum of large Pomeron loops. In Sec.~\ref{sec:amplitude} we calculate the dipole-dipole scattering
amplitude by summing its asymptotic series representation using two different
methods. We conclude in Sec.~\ref{sec:conclusions} by discussing applications
of our results to other high-energy processes.

\section{Summing large Pomeron loops in the dipole approach to QCD}\label{sec:loops}

\begin{figure}[ht]
  \centering
  \leavevmode
  \setlength{\tabcolsep}{3em}
  \begin{tabular}{c c}
    \includegraphics[height=0.42\textwidth]{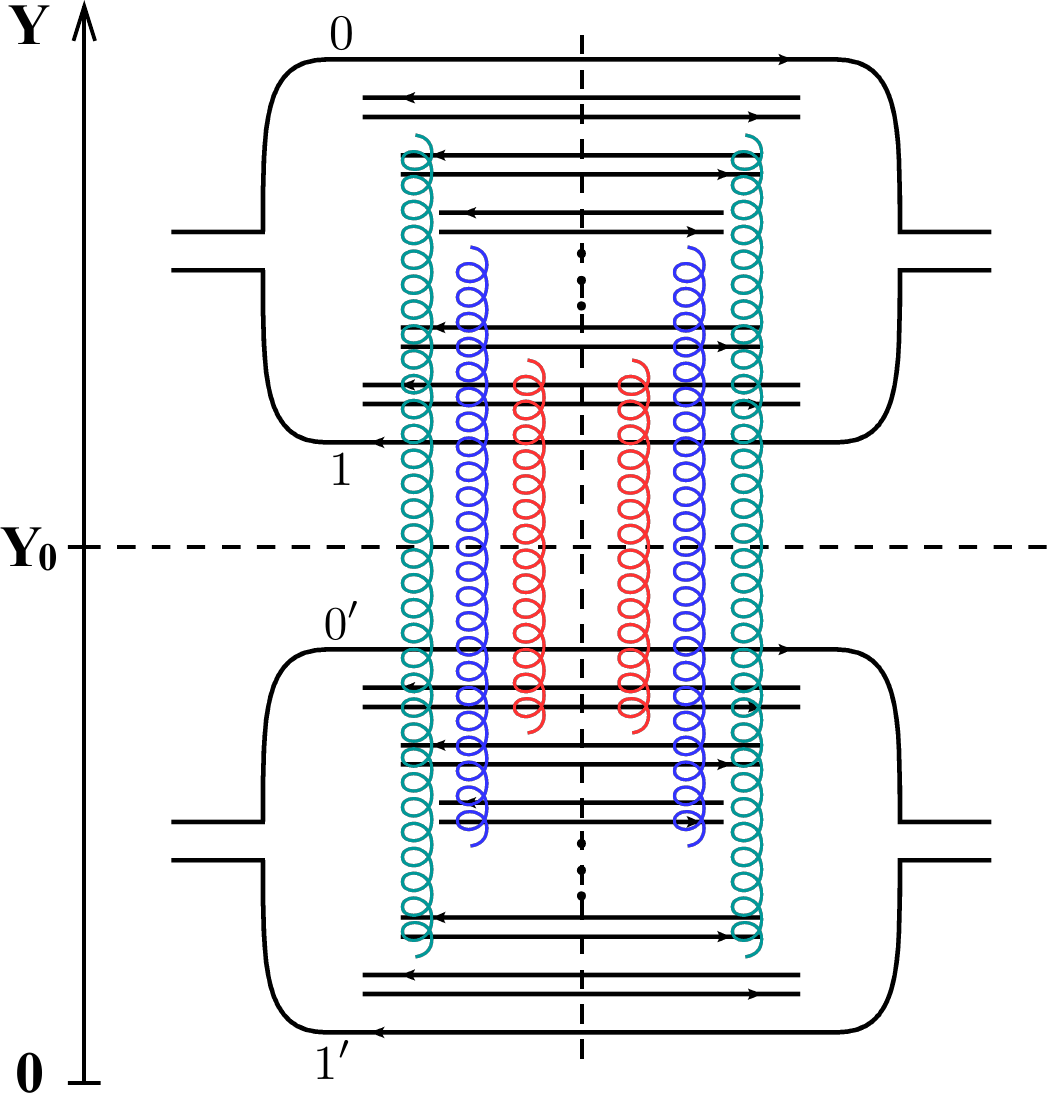} &
    \includegraphics[height=0.42\textwidth]{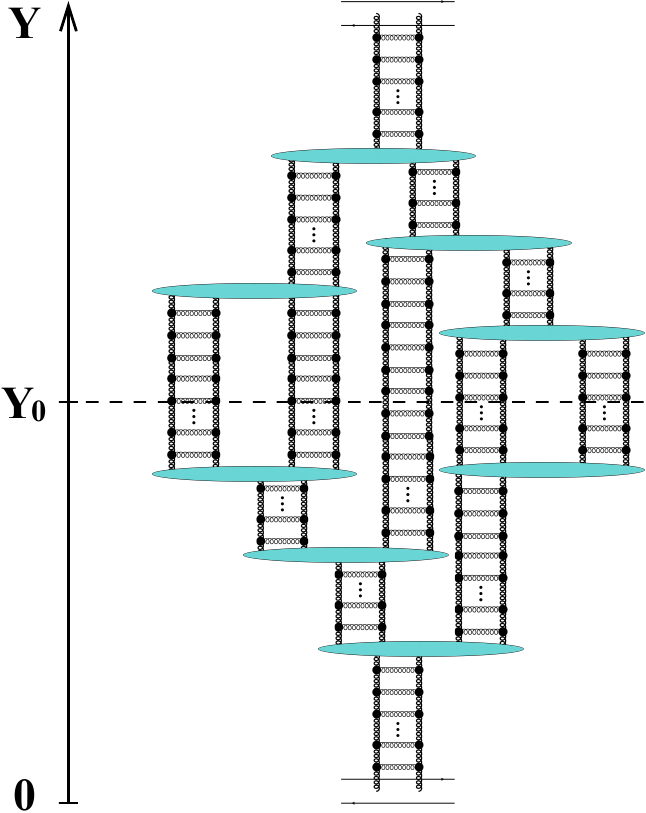} \\[0.8em]
    \hypertarget{himodelA}{\textbf{A}} & \hypertarget{himodelB}{\textbf{B}}
  \end{tabular}
  \caption{Dipole-dipole scattering in
  (A)~the dipole model and (B)~the Pomeron representation. The double lines in (A) represent gluons in the large-$N_c$ limit and are drawn disconnected from the other lines to account for all possible couplings to the quark and antiquark lines. The disconnected $t$-channel gluon lines imply a summation over all possible connections of these lines to both the quarks and the antiquarks in the dipoles.}
  \label{himodel}
\end{figure}

Let us consider the high-energy scattering of a dipole (a heavy quarkonium) of transverse size $r=|\vec x_0-\vec x_1|$ off a dipole of transverse size $r'=|\vec x_{0'}-\vec x_{1'}|$ at relative rapidity $Y\sim\ln s$, where $s$ is the center-of-mass energy squared of the system, and $\vec x_0$, $\vec x_1$, $\vec x_{0'}$, $\vec x_{1'}$ are the transverse coordinates of the heavy quarks and antiquarks of the dipoles $01$ and $0'1'$, respectively. In the framework of Mueller's dipole model \cite{MUDI}, which is formulated in the large-$N_c$ limit ($N_c$ is the number of colors), a fast-moving dipole (the projectile) develops a system of color dipoles in its small-$x$ light-cone wave function before the collision. At the time of the collision, these dipoles interact with the target via two-gluon exchange. When the projectile and the target are both dipoles, each of them develops its own dipole cascade: the dipole $01$ is evolved over a rapidity interval $Y-Y_0$, while the dipole $0'1'$ is evolved over a rapidity interval $Y_0$\footnote{We use the laboratory reference frame (l.r.f.).}.
This is illustrated in Fig.~\hyperlink{himodelA}{\ref*{himodel}A}; the corresponding diagram in the Pomeron representation is shown in Fig.~\hyperlink{himodelB}{\ref*{himodel}B}. 

The analytic expression for the elastic dipole-dipole scattering amplitude obtained by summing large Pomeron loops takes the form \cite{LELU}:
\bea\label{Ndipdip}
N_d^d(Y,\vec r,\vec r',\vec{b})\,\,&=&\,\,\sum_{n=1}^{\infty}(-1)^{n+1}\,n!\,\int\prod_{i=1}^{n}d^2r_i\,d^2b_i\,d^2r'_i\,d^2b'_i\;\ga^{BA}(\vec r_i,\vec r'_i,\vec b_i-\vec b'_i)\nn\\
&\times&\,\,\rho_n\big(Y-Y_0,\vec r,\vec b;\{\vec r_i,\vec b_i\}\big)\,\rho_n\big(Y_0, \vec r',\vec b';\{\vec r'_i,\vec b'_i\}\big),
\eea
where $\ga^{BA}$ is the dipole-dipole scattering amplitude in the Born approximation of perturbative QCD, and $\rho_n$ are the $n$-dipole densities (number densities of radiated dipoles in the dipole wave function). The impact parameter is defined as $\vec{b}=\frac{1}{2}\left(\vec{x}_{0}+\vec{x}_{1}-\vec{x}_{0'}-\vec{x}_{1'}\right)$.

In Ref.~\cite{LELT}, the projectile dipole densities were derived, which take the following form in the saturation region:
\beq \label{RHONF}
\rho_n\Lb Y - Y_0, \vec{r},\vec{b};\{ \vec{r}_i,\vec{b}_i\}\Rb\,\,=\,\,C_n  \prod_{i=1}^n G_{\pom} \Lb z_i\Rb,
\eeq
where the geometric scaling variable $z_i$ is defined as
\beq
z_i \,\,=\,\,\ln\Lb r^2_i\,Q^2_s\Lb Y-Y_0, \vec{b}\Rb\Rb,
\eeq
where $Q_s$ is a new dimensional scale, the saturation momentum, whose rapidity dependence is given by
\beq \label{QS}
Q^2_s\Lb Y, \vec{b}\Rb\,\,=\,\,Q^2_s\Lb Y=0, \vec{b}\Rb \,e^{\kappa\,\bas\,Y\,-\,\frac{3}{2\,\bg} \,\ln \bas\,Y },
\eeq
with $\bas=\alpha_S N_c/\pi$. The value of $\kappa$ is determined by the BFKL kernel (see, for example,
Ref.~\cite{KOLEB}). The unknown coefficients $C_n$ can be found from the Balitsky--Kovchegov (BK) equation, while $G_{\pom}\Lb z_i\Rb$ is the
solution of the BFKL equation (the Green's function of the BFKL Pomeron) in
the saturation region, where it exhibits geometric scaling~\cite{GS}. It
takes the form
\beq \label{BKS2}
G_{\pom}\Lb z_i \Rb  \,\,=\,\, e^{\bg \,z_i},
\eeq
where $\bg = 1 - \gamma_{cr}=\h$. To carry out the calculations with \eq{Ndipdip}, we note that $t$-channel unitarity for the BFKL Pomeron in QCD takes the following form:
\bea \label{UT}
G_{\pom} \Lb Y, \vec{r},\vec{r}',\vec{b}\Rb \,\,&=&\,\, \intl d^2 r_i \,d^2 b_i\, d^2r'_i\, d^2 b'_i\,
\nn \\ &\times&\,\, G_{\pom}\Lb Y - Y_0, \vec{r}, \vec{b} - \vec{b}_i, \vec{r}_i\Rb\,\gamma^{BA}\Lb \vec{r}_i,\vec{r}'_i,\delta \vec{b_i}\Rb\,G_{\pom}\Lb  Y_0; \vec{r}', \vec{b}'_i, \vec{r}'_i\Rb.
\eea
Using this equation, we obtain
\beq \label{SADD1}
S_{d}^{d}\Lb z\Rb \,\,=\,\,1\,\,-\,N_{d}^{d}\Lb z \Rb\,\,=\,\,\sum^\infty_{n=0} \Lb - 1\Rb^n\, n! \,C^2_n\,\Lb G_{\pom}\Lb z\Rb\Rb^n.
\eeq
In Sec.~\ref{sec:amplitude} we propose two methods to sum this asymptotic series.

\section{Dipole-dipole scattering amplitude}\label{sec:amplitude}
\subsection{First method}\label{sec:first}
\begin{figure}[ht]
  \centering
  \includegraphics[width=0.45\textwidth,keepaspectratio]{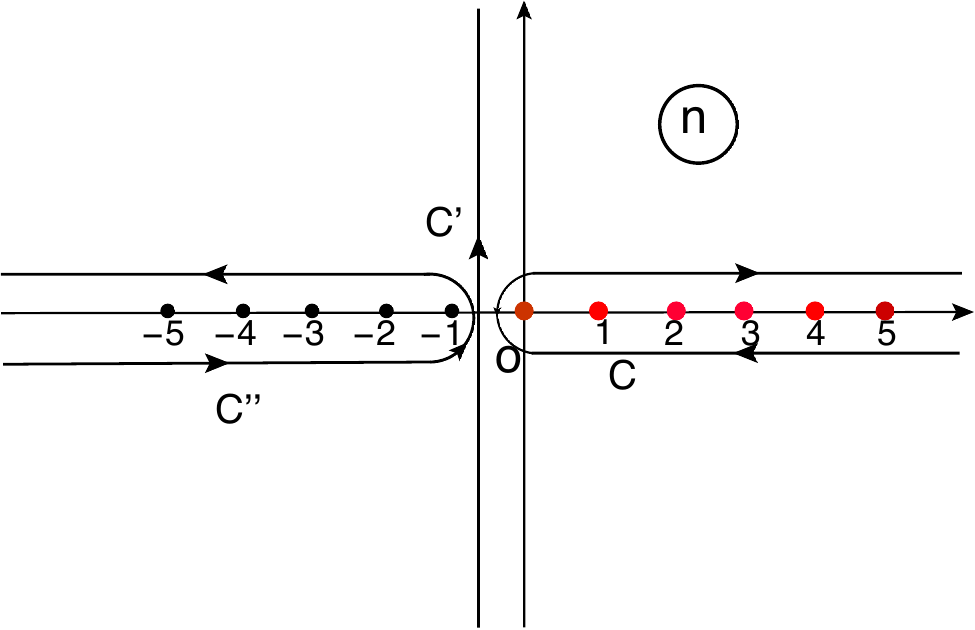}
  \caption{The contours of integration in \eq{eq:contourC}. The red points denote the poles of the integrand in the right half-plane of the complex $n$-plane, including the pole at $n=0$. The black points show the poles in the left half-plane, where $S_d^d\Lb z\Rb$ has double poles.}
  \label{cont}
\end{figure}

In QCD the multi-Pomeron coefficients are found to be
$C_n^2=e^{\bg^2\kappa\,n^2}$ (see Refs.~\cite{LELT,JGC} for other factors), which render the series in \eq{SADD1} non-Borel-summable in the ordinary sense. To sum it, we first write it as a contour integral and then deform the contour to $C''$ encircling the negative integers (see Fig.~\ref{cont}), which continues the terms analytically to negative $n$.

The series in \eq{SADD1} then becomes
\beq\label{eq:contourC}
S^d_d(z)\,\,=\,\,\oint_{C''}\frac{d\,n}{2\,\pi\,i}\,\frac{\pi\,\Ga(n+1)}{\sin(\pi\,n)}\,e^{\bg^2\,\kappa\,n^2\,+\,n\,\bg\,z},
\eeq
where we used $n!=\Ga\left(n+1\right)$. The integrand has double poles at $n=-k$ with $k=1,2,\dots$, since both $\pi/\sin(\pi n)$ and $\Ga(n+1)$ have simple poles there. Formally summing their residue contributions inside the contour $C''$ in Fig.~\ref{cont}, we obtain
\beq \label{QCD9}
S^d_d\Lb z\Rb\,\,=\,\,
-\sum_{k=1}^{\infty} \,\frac{d}{d\,k}\left[\frac{1}{\Gamma\Lb k \Rb}\,e^{\bar{\gamma}^2 \,\kappa\,k^2\,-\,k\,\bar{\gamma}\, z}\right]\,\,=\,\,\sum_{k=1}^{\infty}\,\frac{1}{\Gamma\Lb k\Rb}\,
\underbrace{\left(\psi(k)\,-\,2\bg^2\kappa\,k\,+\,\bg z\right)}_{\text{double-pole residue}}\,e^{\bar{\gamma}^2\,\kappa\,k^2\,-\,k\,\bar{\gamma}\,z},
\eeq
where $\psi(k)=\Gamma'(k)/\Gamma(k)$ is the digamma function. Evaluating the sum over $k$ by the method of
steepest descent, with the saddle point at $k_{SP}=z/\Lb 2\,\bg\,\kappa\Rb$,
we find
\beq \label{QCD10}
S^{d}_{ d}\Lb  z\Rb\,\,=\,\,\frac{\Phi\Lb \frac{z}{2\,\bg\,\kappa}\Rb}{\Gamma\Lb \frac{z}{2\,\bg\,\kappa}\Rb} \exp\Lb -\, \frac{z^2}{4\,\kappa}\Rb,
\eeq
where $\Phi$ is a smooth function of $k_{SP}$, which is equal to $\Phi\Lb k_{SP}\Rb=\frac{\sqrt{\pi}}{\bg\sqrt{\kappa}}\,\psi\Lb k_{SP}\Rb$. Comparing \eq{QCD10} with the Levin--Tuchin solution for deep-inelastic scattering (DIS)~\cite{LETU} $S(z)=C(z)\exp\Lb -z^2/2\kappa\Rb$ (where $C(z)$ is a smooth function), we see that the exponent in our case is reduced by a factor of two, making the amplitude much smaller.

\subsection{Second method}\label{sec:second}
Let us consider the scattering of a dipole of transverse size $r$ at rapidity $Y$ off a dipole of size $r_d$ at rapidity $Y_0$ in the BK approach. This amplitude satisfies the BK equation and can be written as the following series \cite{LELU}:
\beq \label{DDEQ1}
\begin{split}
S\Lb Y-Y_0, \vec{r}, \vec{b}, \vec{r}_d,\vec{b}_d \Rb\,\,&=\,\,\sum_{n=0}^\infty (-1)^n \intl \prod^n_{i=1 } d^2 r_i\,d^2 b_i\,\gamma^{BA}\Lb \vec{r}_i,\vec{b}_i, \vec{r}_d,\vec{b}_d\Rb \rho_{n}\Lb Y-Y_0,\vec{r},\vec{b};\{\vec{r}_i,\vec{b}_i\}\Rb \\
&=\,\,\sum^\infty_{n=0} \Lb - 1 \Rb^n C_n\,e^{\,n\,\bg\, z_d},
\end{split}
\eeq
where $z_d \,\,=\,\,\bas\,\kappa \Lb Y - Y_0\Rb + \xi_{\vec{r},\vec{r}_d}$. In the second equality, we used the
properties of the BFKL Pomeron in the saturation region (see
Ref.~\cite{LELU}). For the geometric scaling solution, the coefficients $C_n$ for the projectile and target dipoles are given by 
\beq \label{DDEQ2}
(-1)^n\,C_n\,\,=\,\,\intl^{\epsilon+i \infty}_{\epsilon-i \infty}\,\frac{d \,\bg z_d}{2\,\pi\,i}\,e^{ - n\,\bg\,z_d}\,S\Lb z_d\Rb;~~~~(-1)^n\,C_n\,\,=\,\,\intl^{\epsilon+i \infty}_{\epsilon-i \infty}\,\frac{d \,\bg \,\bar{z}_d}{2\,\pi\,i}\,e^{ - n\,\bg\,\bar{z}_d}\,S\Lb \bar{z}_d\Rb,
\eeq
with $\bar{z}_d \,\,=\,\,\bas\,\kappa\,Y_0 \,+\, \xi_{\vec{r}_d,\vec{r}'}$.

Using these equations, we can rewrite \eq{SADD1} for $S^d_d$ as follows:
\beq \label{DDEQ4}
S^d_d\Lb z\Rb\,\,=\,\,\sum_{n=0}^{\infty} (-1)^n\,n!\,\,\intl^{\epsilon +i \infty}_{\epsilon-i \infty} \frac{d \,\bg\,z_d}{2\,\pi\,i}\intl^{\epsilon +i \infty}_{\epsilon-i \infty} \frac{d \,\bg\,\bar{z}_d}{2\,\pi\,i}e^{ n\,\bg\, \Lb  z - z_d - \bar{z}_d\Rb} S\Lb z_d\Rb\,S\Lb\bar{z}_d\Rb.
\eeq
To resum the series over $n$, we introduce the Borel transform of the BK amplitude\footnote{This follows from the identity $\int_0^\infty dt\, e^{-t}\,t^n = n!$.}:
\beq \label{DDEQ6}
S\Lb e^{\bg\,z}\Rb\,\,=\,\,\intl^\infty_0\!d t \,e^{-t}\, {\cal B}S\Lb - t\, e^{\bg\,z}\Rb,
\eeq
where the Borel image is
\beq\label{QCD13}
\mathcal{B}S\!\left(-t\,e^{\bar\gamma\,z}\right)\,\,=\,\,\sum_{n=0}^\infty \,\frac{C_n}{n!}\,\left(-t\,e^{\bar\gamma z}\right)^n.
\eeq
Substituting \eq{DDEQ6} into \eq{DDEQ4}, we obtain the following master equation for the dipole-dipole $S$-matrix: 
\beq \label{DDEQ7}
S^d_d\Lb z\Rb\,\,=\,\,\intl^\infty_0 d t \,e^{-t}\, \frac{1}{\bg}\intl^{\epsilon +i \infty}_{\epsilon-i \infty} \frac{d \,\bar{z}_d}{2\,\pi\,i}\underbrace{ {\cal B}S\Lb \ln(- t)/\bg + z - \bar{z}_d\Rb}_{\mbox{BK equation}}\,\,\underbrace{S\Lb\bar{z}_d\Rb}_{\mbox{BK equation}}.
\eeq
In the saturation regions of both ${\cal B}S\Lb \ln (-t)/\bg + z - \bar{z}_d\Rb$ and
$S\Lb\bar{z}_d\Rb$, the master equation reduces to the integral
\beq \label{DDEQ8}
S^d_d\Lb z\Rb\,\,=\,\,\intl^\infty_0 d t \,e^{-t}\, \frac{1}{\bg}\intl^\infty_{- \infty} \frac{d \,\bar{z}_d}{2\,\pi} \,\exp\Lb - \frac{\Lb  \ln(- t)/\bg + z - \bar{z}_d\Rb^2 + \bar{z}^2_d}{2 \,\kappa}\Rb.
\eeq
Taking the integral over $\bar{z}_d$ by the method of steepest descent, with the
saddle point $\bar{z}_{d,SP}  = \h\Lb \ln (-t)/\bar\gamma + z \Rb$, we
reproduce \eq{QCD10}:
\beq \label{DDEQ9}
\begin{split}
S^d_d\Lb z\Rb\,\,&=\,\,\frac{\sqrt{\kappa}}{2 \sqrt{\pi}\,\bg}\intl^\infty_0 d t\, e^{-t} \,\exp\Lb - \frac{\Lb \ln(- t)/\bg + z\Rb^2}{4 \,\kappa} \Rb \\
&\xrightarrow{z \gg 1} H\Lb \frac{z}{2\,\kappa\,\bg}\Rb \Gamma\Lb 1 - \frac{z}{2\,\kappa\,\bg}\Rb\,\exp\Lb - \frac{z^2}{4\,\kappa}\Rb,
\end{split}
\eeq
where $H$ is a smooth function of its argument.

\section{Conclusions}\label{sec:conclusions}

The summation of large Pomeron loops yields the following prediction for dipole-dipole scattering~\cite{LELT, JGC}:
\beq\label{DDEQ10}
N_d^d(z)\,\,=\,\,1\,-\,S_d^d(z)\,\,=\,\,1\,-\,C(z)\exp\left(-\frac{z^2}{4\,\kappa}\right),
\eeq
which coincides with the estimates of the rare-fluctuation approach~\cite{IAMU}. Comparing \eq{DDEQ10} to the Levin--Tuchin result~\cite{LETU}, we see that the magnitude of the exponent in $S_d^d$ is reduced by a factor of two. 
This result captures the main features of the high-energy asymptotic
behavior of the dipole-dipole scattering amplitude. Its stated domain of validity is restricted to the rapidity range $Y\lesssim 1/\alpha_S^4$, with the numerical
factor in this bound still to be determined. To obtain the complete answer,
one needs to sum the contributions of the short Pomeron loops, which we leave for future work.

\begin{figure}[H]
  \centering
  \leavevmode
  \setlength{\tabcolsep}{3em}
  \begin{tabular}{c c}
    \includegraphics[height=0.42\textwidth]{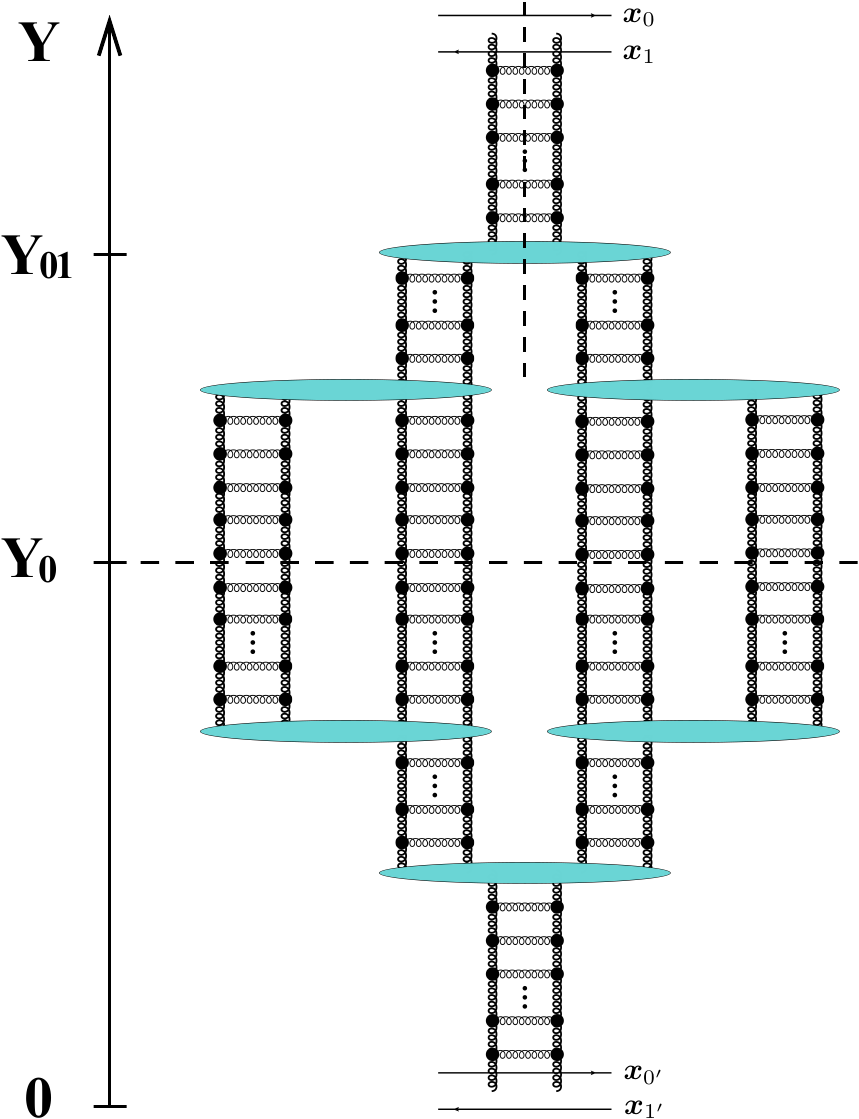} &
    \includegraphics[height=0.42\textwidth]{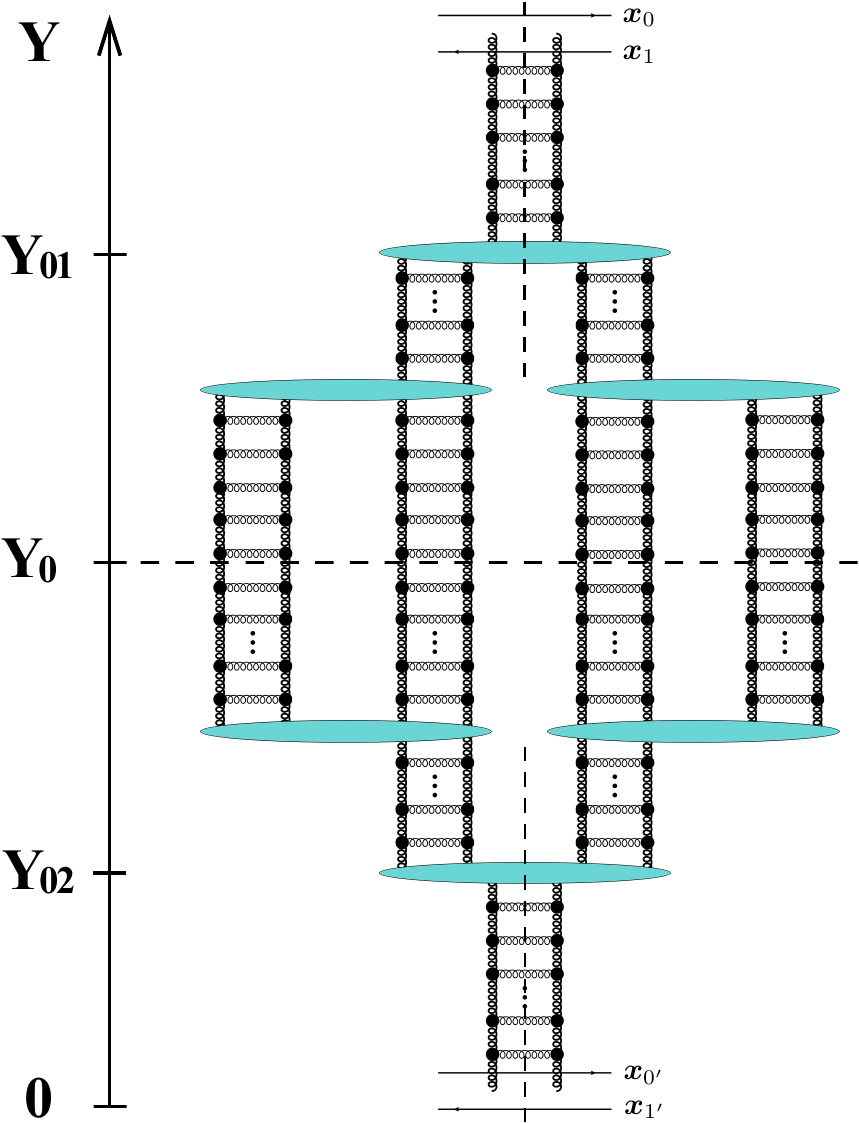} \\[0.8em]
    \hypertarget{appA}{\textbf{A}} & \hypertarget{appB}{\textbf{B}}
  \end{tabular}
  \caption{Diffractive production in dipole-dipole scattering:
  (A)~single diffraction and (B)~double diffraction. The vertical dashed lines
  indicate the cut Pomeron, which is the BFKL Pomeron ladder with all
  gluons being produced.}
  \label{app}
\end{figure}

Finally, we briefly discuss other high-energy processes governed by Pomeron loop dynamics similar to that of elastic dipole-dipole scattering. Fig.~\hyperlink{appA}{\ref*{app}A} and Fig.~\hyperlink{appB}{\ref*{app}B} show typical Pomeron diagrams for single and double diffractive production in such collisions, respectively.

One can see that the elastic dipole-dipole scattering matrix $S_d^d$ serves as the initial condition for the single diffractive dipole-dipole scattering matrix $S^{D}_{dd}$ at $Y=Y_{01}$ and for the double diffractive dipole-dipole scattering matrix $S^{DD}$ at $Y=Y_{01}$ and $Y_{02}=0$~\cite{JGC}:
\beq
S^{D}_{dd}\left(Y=Y_{01},Y_{01},\boldsymbol{x}_0,\boldsymbol{x}_1,\boldsymbol{x}_{0'},\boldsymbol{x}_{1'}\right)\,=\,\left( S^d_d\left(Y=Y_{01},\boldsymbol{x}_0,\boldsymbol{x}_1,\boldsymbol{x}_{0'},\boldsymbol{x}_{1'}\right)\right)^2,
\eeq
and
\beq
S^{DD}\left(Y=Y_{01},Y_{02}=0,Y_{01}-Y_{02}=Y_{12},\boldsymbol{x}_0,\boldsymbol{x}_1,\boldsymbol{x}_{0'},\boldsymbol{x}_{1'}\right)\,=\,\left( S^d_d\left(Y=Y_{12},\boldsymbol{x}_0,\boldsymbol{x}_1,\boldsymbol{x}_{0'},\boldsymbol{x}_{1'}\right)\right)^2.
\eeq
These results, obtained within the framework of high-energy QCD, are therefore directly relevant to existing and future scattering data from accelerators worldwide, and we hope they will stimulate further studies of the BFKL Pomeron calculus.

\section*{Acknowledgements}
We thank Genya Levin and our colleagues at UTFSM for encouraging discussions. This research was supported by Fondecyt (Chile) grant No.~1231829.
J.~G. expresses his gratitude to the Department of Physics at UTFSM (DFIS) and the Institute of Physics at PUCV (IFIS).

\end{document}